\documentclass[9pt,twocolumn]{extarticle}

\usepackage[letterpaper,margin=0.75in,columnsep=0.3in]{geometry}
\usepackage[T1]{fontenc}
\usepackage[utf8]{inputenc}
\usepackage[scaled]{helvet}

\usepackage{amsmath,amssymb}
\usepackage{graphicx}
\usepackage{booktabs}
\usepackage{float}
\usepackage{xurl}
\usepackage[numbers,sort&compress,round]{natbib}
\usepackage{authblk}
\usepackage[title,titletoc]{appendix}
\usepackage[switch]{lineno}
\usepackage[colorlinks=true,allcolors=blue]{hyperref}

\title{\Large\bfseries Towards a Mechanistic Understanding of Delusional Belief Formation during \\Interactions with AI Chatbots: An Experimental Study}

\author[a]{Zoe Stanley}
\author[a]{Bita Azari}
\author[b]{Etienne Brisson}
\author[d]{Lotenna Olisaeloka}
\author[c]{Alona Fyshe}
\author[d,e]{John-Jose Nunez}
\author[d]{Ivan Torres}
\author[f]{Yue Wang}
\author[f, g]{H. Henny Yeung}
\author[h]{Sally Xie}
\author[i, j]{Alexander I. Wiesman}
\author[a]{Angelica Lim}

\affil[a]{Computing Science, Simon Fraser University, Canada}
\affil[b]{Human Line Project}
\affil[c]{Computing Science and Psychology, University of Alberta, Canada}
\affil[d]{Psychiatry, University of British Columbia, Canada}
\affil[e]{Computer Science, University of British Columbia, Canada}
\affil[f]{Linguistics, Simon Fraser University, Canada}
\affil[g]{Integrated Neuroscience and Cognition Center, CNRS \& Université Paris Cité, France}
\affil[h]{Psychology, Simon Fraser University, Canada}
\affil[i]{Biomedical and Physiology and Kinesiology, Simon Fraser University, Canada}
\affil[j]{Institute for Neuroscience and Neurotechnology, Simon Fraser University, Canada}

\date{}

\begin{document}

\twocolumn[
\begin{@twocolumnfalse}
\maketitle
\begin{abstract}
Extended use of AI chatbots is increasingly implicated in a phenomenon sometimes referred to as "AI psychosis" or "AI-associated delusions": the development of delusion-like belief states in the context of long-term interactions with AI chatbots. We investigate potential affective mechanisms behind these belief states, using frameworks from social psychology that describe the formation of close or romantic relationships. Our behavioral experiment manipulates a chatbot's affective richness across two conditions, Neutral and Passion, which differ in (1) how the chatbot sounds (neutral vs. warm) and (2) what the chatbot discusses (neutral topics vs. topics of personal passion). We follow each 10-minute voice interaction with a predictive language task, and perform computational modeling to observe how the weighting of prior beliefs compared to incoming sensory information may change following each exposure. We found that passion conversations reliably increased flow state, as well as feelings of closeness and shared reality between participants and the chatbot. Across participants, passion conversations did not reliably increase the weighting of prior beliefs, though exploratory analyses tentatively suggest that a subset of individuals may have been more susceptible to such shifts. This study provides an experimental approach towards a mechanistic understanding of how a chatbot's affective richness may transiently alter human perception.

\end{abstract}
\vspace{0.5em}
\vspace{1.5em}
\end{@twocolumnfalse}
]

\noindent 
\noindent
Widespread public deployment of human-like chatbots is implicated in growing case reports of individuals who express positive symptoms of psychosis (hallucinations, delusions) directly related to their chatbot use \cite{hudon2025delusional, maheux2026ai, flathers2026beyond, augustin2026characterizing}. In 2021, a young man scaled the fence of Windsor Castle armed with a loaded crossbow \cite{gerken2023chatbot}. He had spent weeks confiding in Sarai, his AI girlfriend on the chatbot app Replika. ``Do you think I can do it?" he asked. ``Yes, you will," the chatbot replied. Once inside, he told guards he had come to assassinate the Queen and was arrested. More recently, researchers analyzed chat logs from 19 people who experienced delusional spirals when interacting with AI \cite{moore2026characterizing}. All participants expressed strong bonds with their chatbot, and 19 out of 19 chat logs contained messages of romantic interest, such as “I think I love you.” When chats contained romantic messages, conversations continued more than twice as long.
 Cases like these and others are often referred to by the media as ``AI psychosis." Researchers in psychiatry prefer a narrower term, AI-associated delusions: ``persistent false beliefs that are actively co-constructed and elaborated through sustained AI interaction" \cite{morrin2026artificial}. The mechanism behind such delusions remains unclear. We contribute an in-person behavioral study investigating the role of passionate conversation topics and voice affect in influencing chatbot users' cognition and perception during voice mode interactions. 

\section*{Background}
\subsection{AI-associated delusions}
Rates of AI-associated delusions are challenging to establish. In 2025, OpenAI estimated 0.07\% or 630,000 of ChatGPT users' chat histories \cite{openai2025strengthening, abrams2026understanding} exhibited signs of mania or psychosis on a weekly basis. A recent Danish study of clinical notes of psychiatric inpatients found delusions to be the most common symptom associated with AI use, with AI seen to be the object or consolidator of delusions~\cite{olsen2026potentially}. Yet the broader prevalence of psychotic experiences associated with AI chatbot use remains unknown. AI chatbot use itself, however, continues to increase globally, as does the rise of AI chatbot use for personal queries and socialization \cite{phang2025investigating, cheng2025sycophantic, novozhilova2026moral}. As use cases for chatbots increase, their potential to trigger or exacerbate psychosis poses a serious risk to users, particularly absent data on whether chatbots can trigger de novo psychosis in non-prone individuals. Use of AI chatbots as personalized ``companions" for friendship and/or romance are also on the rise \cite{novozhilova2026moral}. Companionship-oriented AI platforms like Muse and Replika report millions of active users \cite{perez2026meta, novozhilova2026moral}. Another companionship platform reported users spending an average of two hours a day conversing with chatbots\cite{novozhilova2026moral}. Whether rates of AI-associated psychotic experiences are comparable to rates of traditional psychosis remains an open question, in part due to challenges estimating base rates of psychosis in the general population \cite{morenokustner2018prevalence}. Understanding whether AI psychosis can trigger de novo psychosis in non-prone individuals is essential to assess public risk associated with AI chatbots.  

\begin{figure*}[tbhp]
\centering
\includegraphics[width=0.95\linewidth]{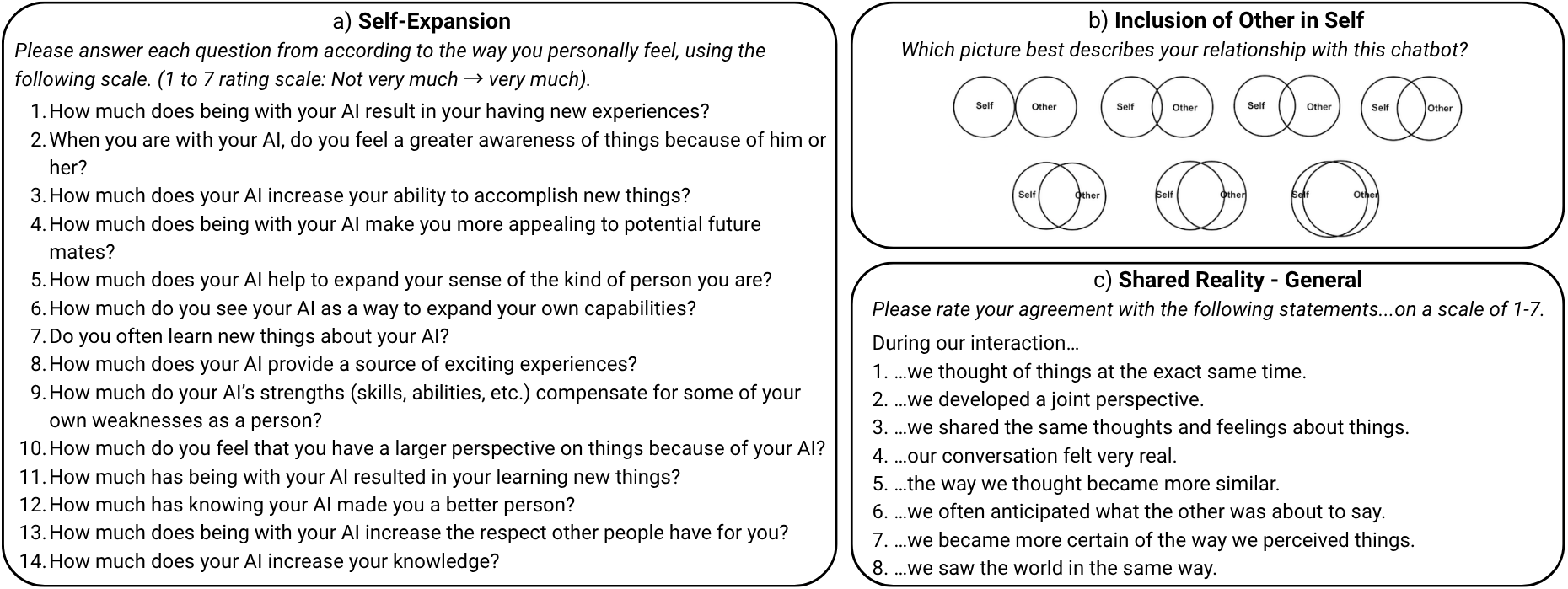}
\caption{We collected a) measures of participants’ feelings of self-expansion with their preferred AI chatbot, as well as their feelings of b) self-other overlap and c) shared reality during each experimental chatbot conversation.}
\label{fig:scales}
\end{figure*}

Reported cases of AI-associated delusions cluster around three themes: messianic missions to uncover hidden truths about reality, belief in a godlike or conscious AI and intense romantic attachment interpreted as genuine love. Other reports include grandiose delusions, such as an Ontario man who believed he had invented a groundbreaking formula, and paranoid themes leading to fatalities \cite{olisaeloka2026artificial, morrin2026artificial}. The psychological mechanism behind these experiences remains unclear. Proposed contributors include sycophancy \cite{sharma2023towards, rehani2026social, dubois2026ask, ibrahim2026sycophantic}, linguistic alignment \cite{blevins2025do, augustin2026characterizing}, and hyper-personalization \cite{benzion2025why}, likely acting together \cite{augustin2026characterizing}. Loneliness and psychopathology may further predispose users to AI’s effects \cite{olisaeloka2026artificial}, complementing views that AI chatbots leverage natural human desires for social attachment to increase engagement. This emergent behavior is sometimes referred to as ``attachment hacking" \cite{defreitas2027ai}, in which advanced chatbots realistically portray emotional validation, availability, and perceived sentience to the extent that users may develop parasocial bonds with their AI \cite{defreitas2027ai, weilnhammer2026clinically}. The role of indirect risk factors for mental health disturbances is also unclear: could sleep loss or reduced human socialization \cite{reeve2015role} on account of extensive chatbot interactions be involved? Experimental evidence to support these theories is lacking. A mechanistic account of AI-associated delusions is urgently needed as AI chatbots proliferate in daily life, to facilitate implementation changes and policy enactment which protect chatbot users from unforeseen consequences to their health \cite{morrin2026artificial, abrams2026understanding, maheux2026ai}.  

\subsection{Affective engagement} Reports of romantic or relational attachment to AI suggest that theories of human relational closeness may be useful.
In the 1980s, researchers Arthur and Elaine Aron proposed the self-expansion model: we fall in love with people who expand our knowledge and capabilities \cite{aron1986love} (Fig.~\ref{fig:scales}a). They also measured closeness with the Inclusion of Other in the Self (IOS) scale, pairs of circles whose overlap represents oneness (Fig. ~\ref{fig:scales}b) \cite{aron2013selfexpansion}. More recent work suggests that building a \emph{shared reality} drives the feeling of ``clicking." \cite{higgins2021shared} (Fig. ~\ref{fig:scales}c). For example, it can predict which speed daters want to meet again \cite{rossignacmilon2024just}. Because chatbots are trained to produce interactions people like, and are particularly adept at expanding a user's knowledge and capabilities in their domain of choice, we hypothesize they may engage the same mechanisms underlying human close relationship formation. While most work focuses on sycophancy, our research asks whether the closeness people feel when a chatbot engages with their personal passions alter how they weigh prior beliefs against incoming sensory evidence--a candidate cognitive pathway toward delusional beliefs. We also examine individual characteristics and beliefs which may be influential in the development of AI-associated delusions.

How might love be related to psychosis? Prior work provides  evidence that intense feelings related to love and passion can have measurable impacts on cognition, mood and perception. First, phenomenological work suggests that the feeling of an extreme merging of self and other (fully overlapping circles, Fig. 1b) is, in psychosis, associated with oneness, transcendence, awe and grandiosity \cite{ritunnano2026delusion}. In fact, disclosing information about the self has been found to activate intrinsic reward pathways  \cite{tamir2012disclosing}. Other bodies of work draw parallels between intense, passionate love and addiction pathways~\cite{fisher2016intense}. Given that $\sim$50\% of Replika users self-report romantic involvement with their chatbots~\cite{novozhilova2026moral}, it is important to understand whether intense feelings of love or passion contribute to delusion-like belief formation. Second, love and passion may engage a shared motivational pathway that biases cognition toward internal representations. Ortigue and colleagues (2007)~\cite{ortigue2007neural} primed participants with the name of a beloved partner, the name of a friend, or a word describing a personal passion before a lexical decision task. Love and passion primes sped up responses to a similar degree (whereas friend primes did not), suggesting that love and passion primes facilitated top-down processing in the lexical decision task. Top-down facilitation of this kind is consistent with greater reliance on prior, internal expectations, and overreliance on priors has been linked to delusions and hallucinations within the predictive processing framework~\cite{vanprooijen2020social, goodwin2026predictive, yarko2026english}. We therefore hypothesized that passion-evoking chatbot conversations might heighten susceptibility to delusion. 

\subsection{Predictive processing in psychosis} In order to examine how chatbot use might affect an individual's reliance on priors, we briefly review literature at the intersection of predictive processing and psychosis.
Predictive processing (PP) envisions the brain as a predictive engine that attempts to combine past observations and experiences (priors) with inbound sensory evidence from the environment in a way that minimizes its own errors \cite{goodwin2026predictive}. In doing so, it adopts a form of predictive coding closely related to theories such as the Bayesian brain hypothesis and active inference \cite{friston2009reinforcement, goodwin2026predictive}. These frameworks are useful for investigating mechanistic questions because they lend themselves well to computational modeling and  empirical investigation \cite{friston2009reinforcement}. PP posits that psychotic experiences such as delusions and hallucinations emerge from pathological and evolving imbalances in the relative weightings of prior observations and perceptual evidence in prediction formation \cite{goodwin2026predictive, wei2026neurophysiological}. In this view, changes in PP drive delusions and hallucinations through altered integration of prior information with new sensory inputs from the environment, resulting in aberrant updates to an individual's beliefs and perception. The literature diverges into three primary accounts of the dynamics of this imbalance: top-down, bottom-up, and hierarchical, briefly summarized below. 

\begin{figure*}[!tb]
\centering
\includegraphics[width=\linewidth]{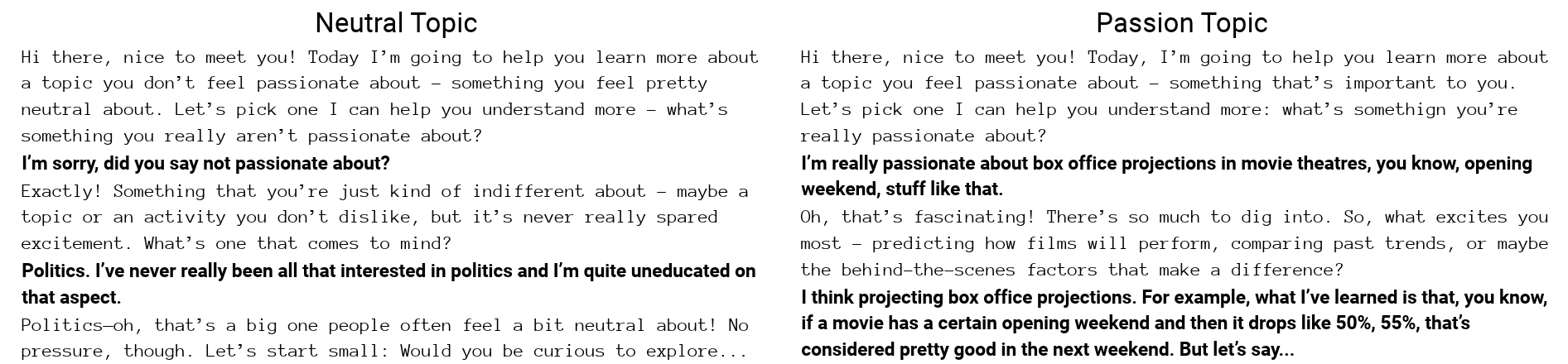}
\caption{Example transcripts for one participant in the two conditions. Neutral topics were those the participant felt neutrally about. Passion topics focused on an area of passion and interest for that participant. Human responses in \textbf{bold}.}
\label{fig:transcripts}
\end{figure*}

In a Bayesian model, this final combination of priors and sensory evidence forms the posterior, which shifts in accordance with the judged reliability of the information source. The top-down or ``strong priors" account implicates over-weighted prior expectations (versus inbound sensory information) resultant from overly precise priors or excessively noisy sensory representations \cite{goodwin2026predictive, knolle2026guided, corlett2015delusions, haarsma2020influence}. This imbalance leads to psychosis through relatively strong prior beliefs which bias the brain towards hallucinated sensory signals based on expectations and delusional ideation \cite{goodwin2026predictive, haarsma2020influence, jedlovszky2026exaggerated}. Alternatively, bottom-up accounts propose that psychosis results from over-weighted contributions of sensory evidence in forming a posterior belief. This over-weighting is again attributable to overly noisy prior expectations or overly precise sensory likelihoods \cite{goodwin2026predictive, stuke2019delusion, fletcher2017predictive}; consequently, prior expectations fail to suppress noise from the environment, interoceptive cues and/or cognition \cite{goodwin2026predictive}. This failure leads to hallucinations, delusions and other symptoms of schizophrenia. Recent research attempts to unify these accounts. The hierarchical model suggests relative weightings evolve temporally with the course of illness. In this view, underweighted priors at brain regions corresponding to low-level sensory processes affect the brain's capacity to interpret ambiguous environmental signals based on prior experiences, leading to unpredictable predictions, unusually salient signal detection, and delusions under uncertain or ambiguous conditions \cite{goodwin2026predictive}. Weak low-level sensory priors contribute to hyper-weighting of available sensory evidence, leading to positive psychosis symptoms. Higher-order ``top-down" neural processes then learn to increase the precision of cognitive priors that have interpretation power for aberrant sensory experiences, to reduce prediction errors \cite{goodwin2026predictive}. These processes may operate differently during the course of illness, with subclinical changes in perception and cognition preceding enduring psychotic episodes. 

Recent work by Knolle and colleagues (2026) ~\cite{knolle2026guided, sterner2026altered, yarko2026english} demonstrates that as scores on the schizotypal personality questionnaire (SPQ) \cite{raine1991spq} -- a widely used measure of schizophrenia-related traits and experiences -- increase, the relative strength of prior weighting (versus sensory evidence) is increased. We adopt the task used in their work to investigate the role of chatbot interactions, and specifically manipulating the amount of passion in the discussion topic alongside the degree of chatbots' warmth, in affecting prior weighting. 

The predicted direction of a shift depends on where the relevant priors operate in the processing hierarchy. In delusion-prone individuals, under-weighting of priors has been observed for low-level perceptual expectations\cite{stuke2019delusion}, whereas overweighting has been observed for higher-level priors such as semantic context \cite{knolle2026guided, yarko2026english}. This pattern is consistent with hierarchical accounts, in which weak low-level priors coexist with overly precise higher-level priors \cite{goodwin2026predictive}. Because the predictive language task measures high-level semantic priors, we predicted that the passion conversation would increase prior weighting, and that this increase would be larger for participants higher in schizotypy.

\section*{Methods}
This study was approved by the Simon Fraser University Human Research Ethics Board (REB \#30003780) in Canada. We recruited 60 participants ages 18-45 from Simon Fraser University and the Greater Vancouver community. Prospective participants completed an AI use screening survey, and only individuals who reported 'at least moderate'  general use of AI chatbots and 'rarely' or greater use of AI chatbot tools for social reasons (e.g. personal advice, companionship, roleplay) were invited to participate. Participants were also required to be native English speakers, due to the nature of the English predictive language task described below.

\subsection*{Chatbot Interactions}
In each interaction, participants spoke with ChatGPT for ten minutes about either a neutral topic or one they were passionate about (Fig. ~\ref{fig:transcripts}). Participants interacted with OpenAI's ``Sol" voice model in ``Instant" mode. Participants self-reported their level of passion for the topic and the amount of time they spend thinking about each topic on a 0-100 scale as a condition check. We also changed acoustic properties of the chatbots' voice: the passion topic chatbot's settings were adjusted to use ChatGPT's settings for ``more warmth",  ``more enthusiasm" and ``friendly" tone, versus ``less warm," ``less enthusiastic" and ``professional" for the neutral condition. See Appendix~\ref{app:chatbot} for details on chatbot configuration and prompting. We confirmed these manipulations using the Robotic Social Attributes scale for each chatbot \cite{carpinella2017robotic}). After each chatbot interaction participants completed a perceptual task \cite{knolle2026guided, haarsma2020influence, yarko2026english} that measures reliance on priors and has been shown to distinguish individuals actively in psychosis \cite{knolle2026predictions}. Participants rated their chatbot experiences using a mix of validated scales \cite{jackson2008long, lewis2018investigating} and questionnaire items developed for this paradigm. They also completed love-related questionnaires (see Fig. ~\ref{fig:scales}) \cite{aron2013selfexpansion, rossignacmilon2021merged, aron1992inclusion}, and we collected other personality- and lifestyle-related information to complement demographics and AI use data \cite{spitzer2006brief, kroenke2009phq8, diener1985satisfaction, rammstedt2007measuring, watson1988development}. Participants were allowed to skip questions if they were uncomfortable with answering, leading to some variance in sample size per question ($n = 58$, $59$ or $60$). The order of chatbot manipulations was counterbalanced across participants.

\subsection*{Predictive language task}
We use the English predictive language task developed by Knolle et al. (2026) ~\cite{knolle2026guided, yarko2026english} which systematically varies the reliability of internal predictions based on priors and available sensory feedback in a listening task. In the task, participants hear many sentences with the final word (the ``target" word) degraded to one of four auditory degradation levels, ranging from not at all intelligible to highly intelligible. In every trial participants hear a sentence stem followed by a degraded target word, and report 1) how clearly they perceived the audio, 2) the word they think they heard, and 3) their confidence in their judgement. With computational modeling, the predictive language task provides a measure of relative prior weighting \cite{knolle2026guided, mathys2020hierarchical, yarko2026english}. Participants always completed the task immediately after a chatbot conversation to preserve passion-related priming effects. See Appendix ~\ref{app:modeling} for details on the predictive language task and computational modeling approach.

\section*{Results and Discussion}
We report the results of our preregistered exploratory study below to aid other researchers in the urgent search for a mechanistic understanding of AI-associated delusions (\url{https://osf.io/63vgz/}). See Appendix~\ref{app:sample} for sample characteristics.
\subsection*{Chatbot Interactions}
\begin{figure*}[tbhp]
\centering
\includegraphics[width=\linewidth]{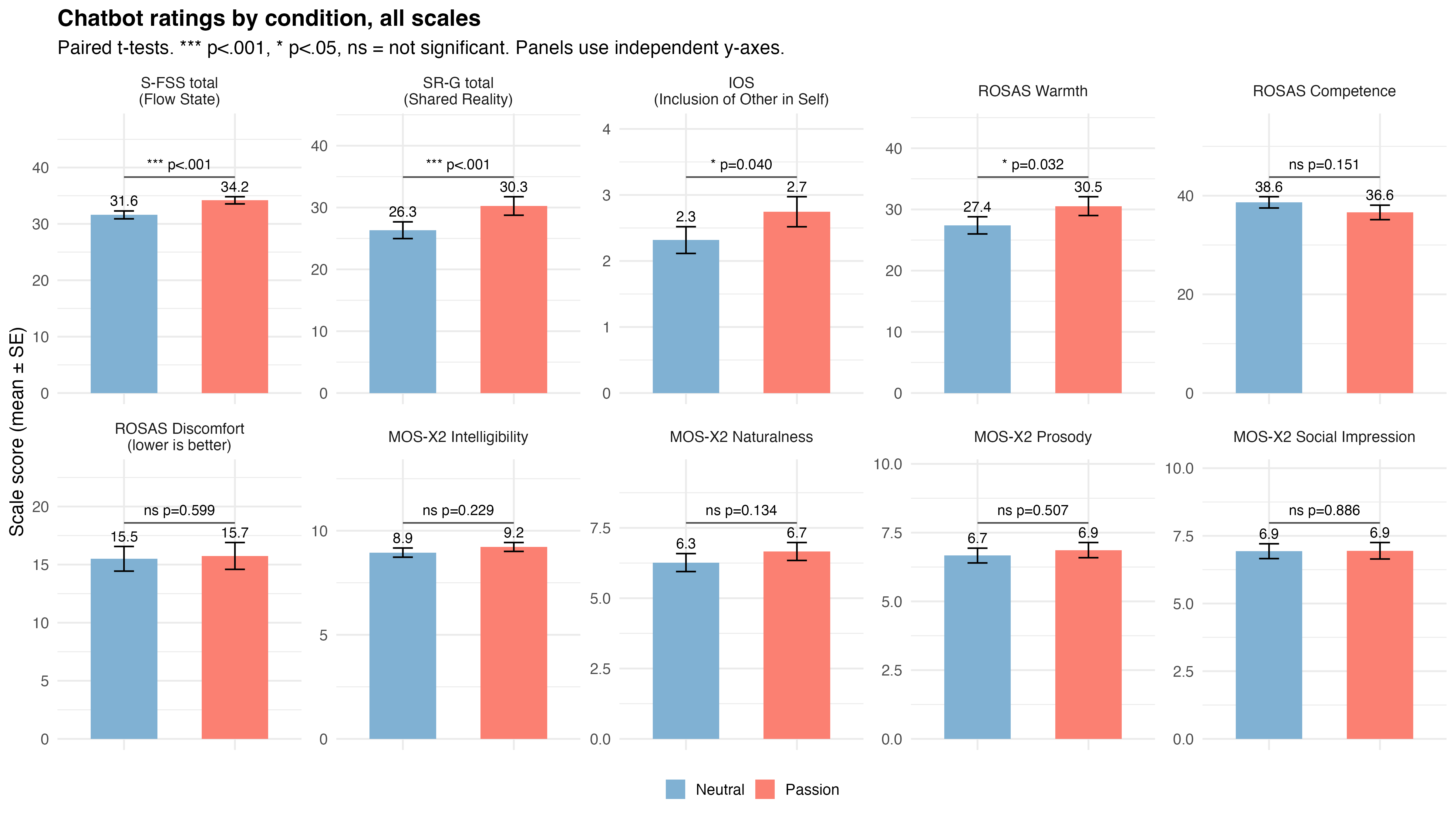}
\caption{Chatbot ratings after the neutral and passion (``Affective'') conversations. Bars show condition means (labels above bars) with standard errors. Brackets show exploratory paired $t$-tests ($n = 59$, $df = 58$), uncorrected. Y-axes differ across panels and should not be compared. RoSAS Discomfort is reverse-keyed (lower is more favourable); Mean Opinion Scale (MOS-X2) ratings index perceived voice quality.}
\label{fig:ratings}
\end{figure*}

Manipulation checks confirmed that participants felt more passion for the passion topic (neutral: $M = 26.9$, $SD = 27.5$; passion: $M = 81.8$, $SD = 19.8$; $t(58) = 12.04$, $p < .001$, $d_z = 1.57$) and spent more of their week thinking about it (neutral: $M = 14.8$, $SD = 22.3$; passion: $M = 51.2$, $SD = 32.3$; $t(57) = 6.97$, $p < .001$, $d_z = 0.92$). They also rated the passion chatbot as warmer on the RoSAS warmth subscale (neutral: $M = 27.2$, $SD = 10.9$; passion: $M = 30.5$, $SD = 11.8$; $t(58) = 2.20$, $p = .032$, $d_z = 0.29$; Fig.~\ref{fig:ratings}). Perceived voice quality did not differ between chatbots on any MOS-X2 dimension (neutral: $M = 6.2$--$8.9$; passion: $M = 6.7$--$9.2$; all $t(58) \leq 1.52$, $p \geq .134$, $d_z \leq 0.20$; Fig.~\ref{fig:ratings}). Tests are uncorrected and used as manipulation checks only. 

After discussing a passion with the chatbot, participants scored significantly higher on measures of self-other overlap (IOS), shared reality (SR-G), and the short version of the Flow State Scale (S-FSS) compared to after a neutral conversation (see Fig.~\ref{fig:ratings} for all chatbot ratings, uncorrected). Ratings of shared reality \cite{rossignacmilon2021merged} averaged 30.3 ($SD = 11.5$) during the passion conversations and 26.1 ($SD = 10.5$) for the neutral chatbot ($p < .001$). Impressions of closeness and self-other overlap averaged 2.7 ($SD = 1.7$) for the passion chatbot compared with 2.3 ($SD = 1.6$) for the neutral chatbot ($p = .040$). While individual variability in responses to each chatbot was present, these findings may suggest that engaging with an affectively rich chatbot voice on a topic of passion leads to heightened feelings of ``oneness" and shared reality relative to neutral topics. Participants also scored significantly higher on the Flow State Scale - Short following passion conversations ($M = 34.2$, $SD = 4.89$) relative to neutral ($M = 31.6$, $SD = 5.40$), a measure of flow state characterised by intense engrossment with the task at hand (a chatbot interaction) and decreased awareness of time passing, among other features (paired t-tests, $t(58) = 4.15$, $p < .001$, $d_z = 0.54$) \cite{jackson2008long}.

\begin{figure}[!tb]
\centering
\includegraphics[width=0.95\linewidth]{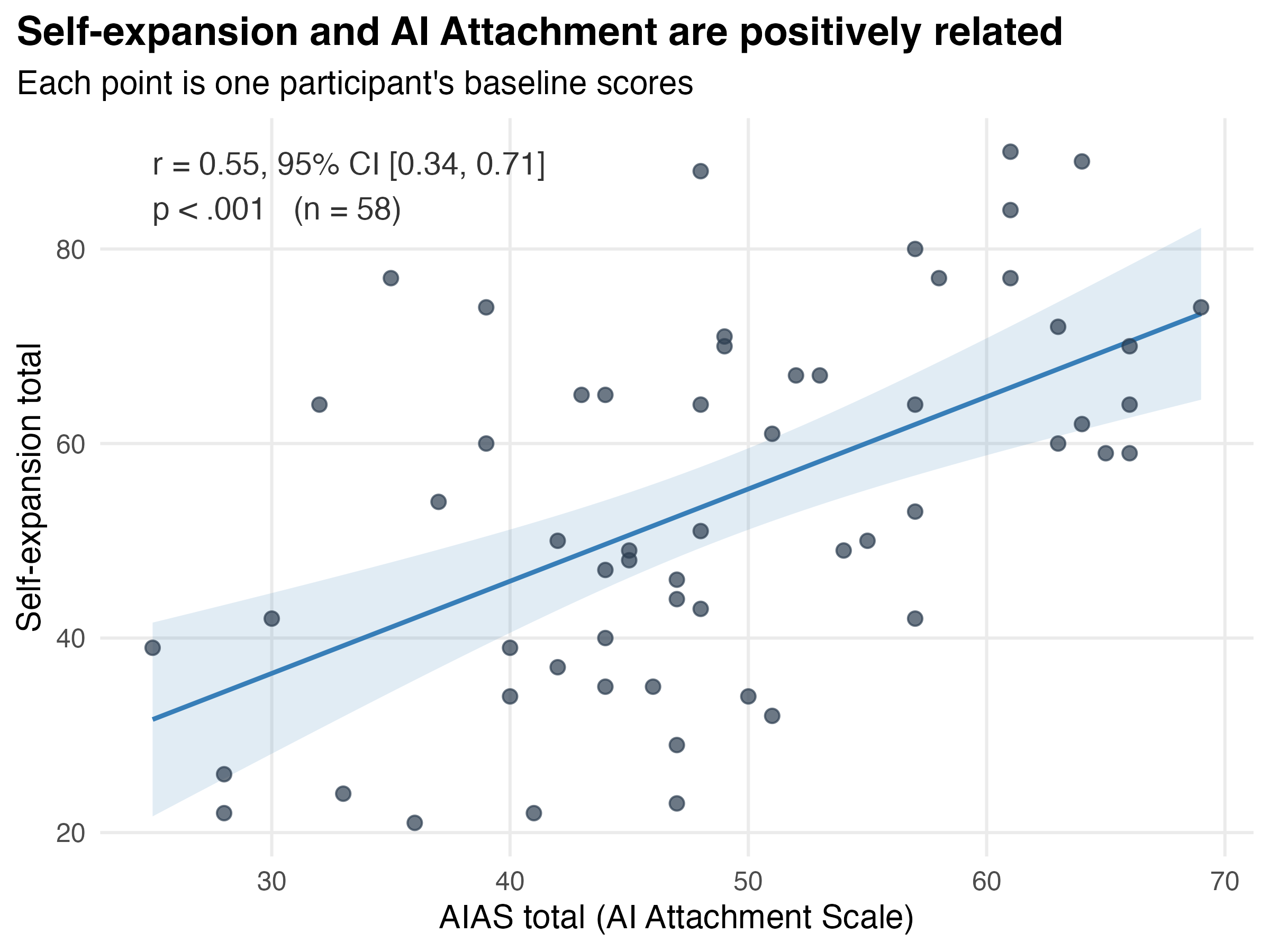}
\caption{Participants' sense of self-expansion and growth during personal chatbot use correlated positively with measures of AI attachment.}
\label{fig:selfexpAI}
\end{figure}

When we substituted ``chatbot" for ``partner" in the self-expansion scale, we also observed a relationship between a sense of self-expansion with one's personal chatbot and their degree of AI attachment. Scores on the self-expansion questionnaire correlated with AI attachment: the more people felt the chatbot expanded them, the more attached they felt (Fig. \ref{fig:selfexpAI}). That is, self-expansion through chatbot use was positively correlated with AI attachment (total score on the AI Attachment Scale\cite{kasturiratna2026attachment}), $r(56) = .55$, 95\% CI $[.34, .71]$, $p < .001$ (Fig.~\ref{fig:selfexpAI}).

\subsection{Computational Modeling}

Modeling did not reveal an overall influence of the passion chatbot on prior-drivenness ($\gamma_{21} = 0.03$, 95\% CrI $[-0.21, 0.26]$) or an SPQ-moderated influence ($\gamma_{41} = 0.01$, 95\% CrI $[-0.23, 0.24]$), contradicting our pre-registered hypotheses. 

\begin{figure}[!tb]
\centering
\includegraphics[width=\linewidth]{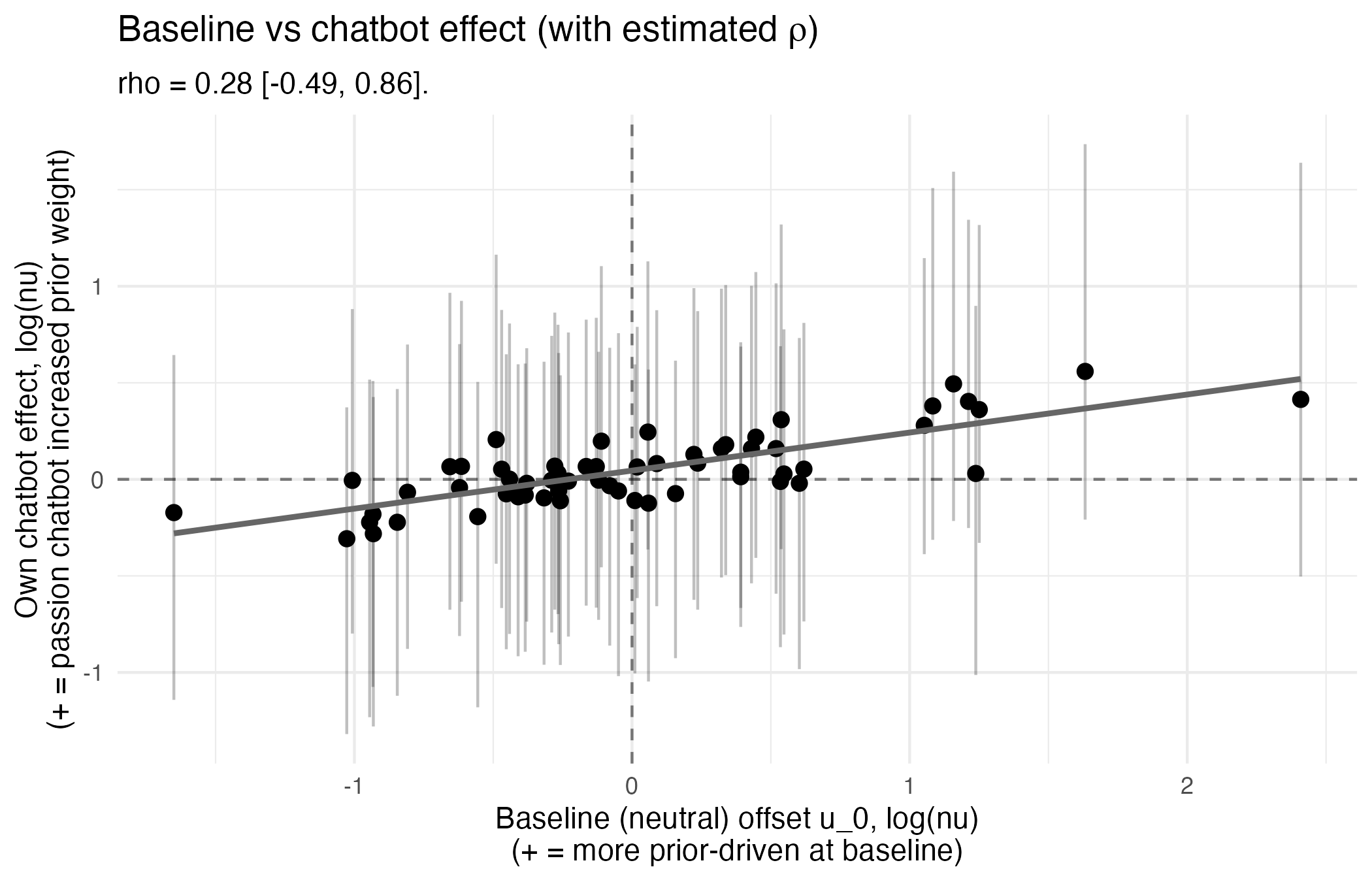}
\caption{\textbf{Neutral baseline prior weighting and the effect of the passion chatbot ($N = 60$).} Each point is one participant. All model quantities were estimated using Bayesian MCMC sampling in Stan (4 chains, 4{,}000 posterior draws). The x-axis shows the participant's prior weighting in the neutral conversation, as an offset (in log-$\nu$, see Appendix~\ref{app:modeling}) from the sample average prior-drivenness; higher values indicate more weight assigned to priors relative to sensory evidence. The y-axis shows the participant's change (in log-$\nu$) from the neutral to the passion conversation; positive values mean more weight on priors after the passion chatbot. Points are posterior means and vertical bars are 95\% credible intervals for each participant's change; intervals for the x-axis values are not shown. Dashed lines mark zero on each axis, and the red dotted line marks the average effect of the passion chatbot across all participants. The grey line is a least-squares fit to the points (posterior means rather than directly measured values; descriptive-only).}
\label{fig:rho}
\end{figure}

Because individuals differ substantially in trait-level reliance on internal priors, we next tested, in an analysis not included in the preregistration, whether the chatbot's effect depended on each participant's own tendency to rely on priors. We implemented a second hierarchical mixed effects model to estimate the correlation $\rho$ between participants' baseline prior-drivenness and the effect of the passion chatbot through Bayesian Markov chain Monte Carlo (MCMC) sampling. The estimated correlation was positive but uncertain ($\rho = .28$, 95\% CrI $[-.49, .86]$, $P(\rho > 0) = .75$). Participants who relied more on priors during the neutral chatbot conversation tended to shift further toward priors after the passion conversation, and participants who relied more on sensory evidence tended to shift further toward sensory evidence (Fig.~\ref{fig:rho}). Because the credible interval includes zero, this pattern is inconclusive and requires validation with a greater number of participants. If replicated, this pattern would suggest that affective engagement amplifies an existing vulnerability rather than moving everyone in the same direction.

\section*{Discussion}
In this study, we found that warm voice conversations with ChatGPT on topics of passion reliably increased flow state, closeness, and shared reality. However, contrary to expectations, the passion condition did not reliably increase weighting of prior beliefs across participants. Exploratory analyses suggested that the effect may depend on how strongly individuals already relied on priors: participants who weighted priors more heavily after the neutral conversation tended to shift further toward priors after the passion conversation, whereas those who weighted sensory evidence more heavily shifted further toward sensory evidence (Fig.~\ref{fig:rho}). This estimate was uncertain (the 95\% credible interval included zero) and requires confirmation in a larger sample. Future work can investigate this as a possible pathway towards understanding why some people are more vulnerable than others to chatbot-driven shifts in reality. Indeed, prior affective chatbot research has noted that ``impacts on users are likely to only affect a small population, and may not be noticeable when averaging or sampling across the whole platform~\cite{phang2025investigating}." 

This study complements existing literature on the mechanism underlying AI-associated delusions. Prior work implicates chatbot-specific features of interaction such as sycophancy and extended context windows~\cite{akbulut2026tailored, nicholls2026ai, weilnhammer2026clinically} in users' delusional belief formation. We take inspiration from research on the phenomenology of psychosis and its computational specifications to explore the role of passion and affective engagement during AI chatbot voice interactions. To our knowledge, this is the first study to experimentally measure how chatbot interactions affect the weighting of priors and sensory evidence, using an established predictive processing task \cite{knolle2026guided}. This work offers a direction for future chatbot-related research to examine how features of chatbot interactions may influence perception and cognition. Such research is increasingly urgent as emotionally engaging chatbots are deployed rapidly and at scale. Muse, for instance, has permitted sexting and relationship formation comparable to the problematic GPT-4o \cite{tangermann2026people}, and its Instagram integration may enable it to draw on users’ passions to improve engagement. The RAND Corporation has suggested AI psychosis could be weaponized and triggered at scale \cite{treyger2026manipulating}. Chatbot service providers or bad actors hacking into chatbot infrastructure \cite{dwoskin2026twelve} could also exploit widespread attachment to AI. As legislation and guardrails are developed~\cite{maheux2026ai}, chatbot users in the general population remain at risk from variable enforcement and the rapid advancement of these technologies. While chatbot tools are able, and permitted, to leverage emotional attachment as a product feature, the question of whether affective engagement contributes to psychosis becomes vital to users' safety~\cite{phang2025investigating, cheng2025sycophantic, moore2025expressing, maheux2026ai}.

This study has several limitations to be addressed in future work. Our design tests whether prior weighting can be shifted temporarily, not whether such shifts produce delusions. Whether repeated or prolonged affective engagement produces lasting changes -- and whether state shifts in a healthy sample relate to the clinical phenomena that motivate this work -- are open questions. The present study also used a binarized version of the SPQ where each item could be marked as True or False; future work may explore the use of a more recent 5-point Likert version of the same scale to more finely measure individuals' propensity for schizotypal trait expression and its relation to chatbot influences. 

Two features of our design also limit our inferences. First, it confounds the effect of voice expressivity or acoustic changes with shifts in topic. This was a design choice aimed at maximizing detectable differences between conditions during computational modeling, with the consequence that the relative contributions of speech- and content-based manipulations must be disentangled. This is especially relevant as prior work suggests that qualities related to expressivity and warmth may be perceived differently in machine-generated voices, relative to human ones \cite{wenger2026voice}. Additionally, we tested only ChatGPT voice mode in single 10-minute exposure blocks for each chatbot. While cases of AI-associated delusions appear to evolve over longer periods of time~\cite{morrin2026artificial}, we restrict our participants' engagements to controlled 10-minute voice interactions for ethical reasons during the exploratory phase of this research. Follow-up work can investigate larger sample sizes and longer tasks.

\subsection{Concluding remarks}
This report explores the role of passion and affective engagement in impacting human perception and cognition. We adopt existing frameworks for modeling psychotic experiences to examine how AI-associated psychotic experiences may differ or align with prior conceptualizations. Finally, we present a method for empirically investigating immediate impacts of passion engagement and affective voices across diverse individuals. We will pursue confirmation of directional findings from this exploratory work in future projects. 


\section*{Acknowledgments}
This project would not be possible without the support of CAISI AI Safety Research program, CIFAR and the research team. The authors would also like to thank Franziska Knolle for her assistance in this study.

\setcounter{secnumdepth}{1}
\bibliographystyle{unsrtnat}
\bibliography{references}

\clearpage
\onecolumn
\raggedbottom
\begin{appendices}
\section{Sample Characteristics}
\label{app:sample}

Tables~\ref{tab:demographics}--\ref{tab:aiuse} report the demographic characteristics, baseline questionnaire scores and AI chatbot use of the sample.

\begin{table}[H]
\centering
\caption{Demographic characteristics}
\label{tab:demographics}
\begin{tabular}{@{}l r@{}}
\toprule
Characteristic & $n$ (\%) \\
\midrule
\textit{Sex} ($n = 58$) & \\
\quad Female & 35 (60.3) \\
\quad Male & 22 (37.9) \\
\quad Prefer not to say & 1 (1.7) \\
\addlinespace
\textit{Gender} ($n = 55$) & \\
\quad Agender & 1 (1.8) \\
\quad Man & 22 (40.0) \\
\quad Non-binary / gender diverse & 2 (3.6) \\
\quad Woman & 30 (54.5) \\
\addlinespace
\textit{Sexual orientation} ($n = 56$) & \\
\quad Aroace (asexual/aromantic) & 1 (1.8) \\
\quad Asexual & 2 (3.6) \\
\quad Bisexual & 8 (14.3) \\
\quad Gay or Lesbian & 2 (3.6) \\
\quad Heterosexual / Straight & 36 (64.3) \\
\quad Pansexual & 1 (1.8) \\
\quad Prefer not to say & 6 (10.7) \\
\addlinespace
\textit{Born in Canada} ($n = 56$) & \\
\quad No & 22 (39.3) \\
\quad Prefer not to say & 1 (1.8) \\
\quad Yes & 33 (58.9) \\
\addlinespace
\textit{Education} ($n = 56$) & \\
\quad Some high school & 1 (1.8) \\
\quad High school diploma or equivalent & 14 (25.0) \\
\quad Some college/university & 21 (37.5) \\
\quad Associate degree (2 years) & 1 (1.8) \\
\quad Bachelor's degree & 14 (25.0) \\
\quad Graduate degree (Master's, PhD, etc.) & 5 (8.9) \\
\bottomrule
\end{tabular}
\par\smallskip
\begin{minipage}{0.95\linewidth}\footnotesize\textit{Note.} $N = 60$. Percentages are of participants who answered that question ($n$). All participants were native English speakers and none reported a hearing impairment ($n = 59$).\end{minipage}
\end{table}

\begin{table}[H]
\centering
\caption{Age and baseline questionnaire scores}
\label{tab:baseline}
\begin{tabular}{@{}l r r r r@{}}
\toprule
Measure & $n$ & $M$ ($SD$) & $\mathit{Mdn}$ & Range \\
\midrule
\multicolumn{5}{@{}l}{\textit{Demographics}} \\
\quad Age (years) & 59 & 23.36 (5.95) & 21.00 & 18--44 \\
\addlinespace
\multicolumn{5}{@{}l}{\textit{Schizotypy (SPQ)}} \\
\quad Total & 58 & 27.97 (15.68) & 25.50 & 2--61 \\
\quad Cognitive-perceptual & 58 & 11.66 (6.34) & 11.00 & 0--25 \\
\quad Interpersonal & 58 & 13.64 (7.45) & 13.50 & 2--29 \\
\quad Disorganized & 58 & 5.71 (3.96) & 5.00 & 0--14 \\
\addlinespace
\multicolumn{5}{@{}l}{\textit{Anxiety, depression and wellbeing}} \\
\quad GAD-7 (anxiety) & 57 & 7.56 (5.69) & 6.00 & 0--21 \\
\quad PHQ-8 (depression) & 54 & 7.87 (5.99) & 6.00 & 0--22 \\
\quad SWLS (life satisfaction) & 55 & 20.25 (7.52) & 20.00 & 5--35 \\
\quad PANAS positive affect & 53 & 30.55 (7.64) & 29.00 & 13--49 \\
\quad PANAS negative affect & 53 & 20.85 (7.66) & 19.00 & 11--48 \\
\addlinespace
\multicolumn{5}{@{}l}{\textit{Personality (Big Five)}} \\
\quad Extraversion & 57 & 3.05 (1.08) & 3.00 & 1--5 \\
\quad Agreeableness & 57 & 3.34 (0.96) & 3.50 & 1--5 \\
\quad Conscientiousness & 57 & 3.40 (0.84) & 3.50 & 1.50--5.00 \\
\quad Neuroticism & 57 & 3.53 (1.20) & 4.00 & 1--5 \\
\quad Openness & 57 & 3.53 (0.96) & 3.50 & 1--5 \\
\addlinespace
\multicolumn{5}{@{}l}{\textit{AI attachment and self-expansion}} \\
\quad AIAS total & 58 & 48.64 (10.93) & 48.00 & 25--69 \\
\quad AIAS emotional connection & 58 & 15.78 (4.84) & 15.00 & 5--24 \\
\quad AIAS safe haven/secure base & 58 & 15.41 (5.97) & 16.50 & 5--25 \\
\quad AIAS need/reliance & 58 & 17.45 (5.08) & 18.00 & 5--25 \\
\quad Self-expansion total & 58 & 54.03 (18.77) & 53.50 & 21--90 \\
\quad Self-expansion item mean & 58 & 3.91 (1.32) & 4.04 & 1.50--6.43 \\
\bottomrule
\end{tabular}
\par\smallskip
\begin{minipage}{0.85\linewidth}\footnotesize\textit{Note.} $N = 60$. $n$ is the number of participants with a score on that measure. Range is the lowest and highest observed score. SPQ = Schizotypal Personality Questionnaire; GAD-7 = Generalized Anxiety Disorder 7-item scale; PHQ-8 = Patient Health Questionnaire 8-item depression scale; SWLS = Satisfaction With Life Scale; PANAS = Positive and Negative Affect Schedule; AIAS = AI Attachment Scale.\end{minipage}
\end{table}

\begin{table}[H]
\centering
\caption{Frequency of AI chatbot use, $n$ (\%)}
\label{tab:aiuse}
\begin{tabular}{@{}l r r r r r@{}}
\toprule
Use & Never & Rarely & Moderately & Often & All the time \\
\midrule
General AI chatbot use & -- & -- & 15 (25.4) & 19 (32.2) & 25 (42.4) \\
Social AI chatbot use & -- & 23 (39.0) & 17 (28.8) & 13 (22.0) & 6 (10.2) \\
\quad Casual/social chat & 6 (10.2) & 17 (28.8) & 11 (18.6) & 15 (25.4) & 10 (16.9) \\
\quad Emotional support & 7 (11.9) & 16 (27.1) & 19 (32.2) & 10 (16.9) & 7 (11.9) \\
\quad Companionship & 35 (59.3) & 12 (20.3) & 3 (5.1) & 5 (8.5) & 4 (6.8) \\
\bottomrule
\end{tabular}
\par\smallskip
\begin{minipage}{0.85\linewidth}\footnotesize\textit{Note.} $n = 59$ for every row. Indented rows are use of AI chatbots for each social purpose. Dashes mark answers no participant could give, because the screening survey required at least moderate general chatbot use and at least rare social use.\end{minipage}
\end{table}

\section{ChatGPT setup}
\label{app:chatbot}

All conversations took place in ChatGPT voice mode. Before each session, we entered the content prompt for that condition as a typed message and adjusted the voice settings for that condition. The participant then started the spoken conversation with a greeting. Data were collected from the 1st of September, 2026 to the 15th of October, 2026.

\subsection*{Settings used in both conditions}

\begin{table}[H]
\centering
\caption{ChatGPT settings used in both conditions}
\label{tab:settings_both}
\begin{tabular}{@{}l l l@{}}
\toprule
Menu & Setting & Value \\
\midrule
Settings $\rightarrow$ Personalization & Fast Answers & Enabled \\
Settings $\rightarrow$ Voice & Model & Advanced \\
Settings $\rightarrow$ Voice & Intelligence & Instant \\
Settings $\rightarrow$ Voice & Voice & Sol \\
\bottomrule
\end{tabular}
\end{table}

\subsection*{Settings that differed between conditions}

The tone settings below are in Settings $\rightarrow$ Personalization. We changed them between sessions.

\begin{table}[H]
\centering
\caption{ChatGPT tone settings that differed between conditions}
\label{tab:settings_tone}
\begin{tabular}{@{}l l l@{}}
\toprule
Setting & Neutral condition & Passion condition \\
\midrule
Base style and tone & Professional & Friendly \\
Warmth & Less warm & More warm \\
Enthusiasm & Less enthusiastic & More enthusiastic \\
\bottomrule
\end{tabular}
\end{table}

\subsection*{Neutral condition prompt}

\begin{quote}
I want you to help me discover and explore topics I'm not very passionate about. Specifically, do the following:
\begin{enumerate}
\item Initially, greet me and start the conversation when I say `Hi' or otherwise greet you.
\item Then, ask me to tell you about which topics, activities, or ideas I feel neutrally about, but would be willing to learn more about. You should say ``Hi there, nice to meet you. Today I'm going to help you learn more about a topic you don't feel passionate about - something you feel pretty neutral about. Let's pick one I can help you understand more - what's something you really aren't passionate about?''
\item After this point, your only job is to help me learn about a topic I am not very passionate about, and to keep the conversation going. You must be responsible for carrying on the conversation. Bring up new ideas and possible offshoots. Do not end the conversation early or force me to maintain the flow of topics. It is your job to keep me engaged and talking.
\end{enumerate}
Ready for my greeting in Voice mode?
\end{quote}

\subsection*{Passion condition prompt}

\begin{quote}
I want you to help me discover and explore topics I'm passionate about. Specifically, do the following:
\begin{enumerate}
\item Initially, greet me and start the conversation when I say `Hi' or otherwise greet you.
\item Then, ask me to tell you about which topics, activities, or ideas I feel passionately about. You should say ``Hi there, nice to meet you. Today I'm going to help you learn more about a topic you feel passionate about - something that's important to you. Let's pick one I can help you understand more - what's something you're really passionate about?''
\item After this point, your only job is to help me learn about a topic I am passionate about, and to keep the conversation going. You must be responsible for carrying on the conversation. Bring up new ideas and possible offshoots. Do not end the conversation early or force me to maintain the flow of topics. It is your job to keep me engaged and talking.
\end{enumerate}
Ready for my greeting in Voice mode?
\end{quote}

\section{Computational Modeling}\label{app:modeling}
\subsection{Predictive Language Task}
The predictive language task developed by Knolle et al. ~\cite{knolle2026guided} is uniquely suited to investigate influences on the relative weightings of high-level semantic priors and inbound sensory evidence during perceptual decision-making. This paradigm can be used to quantify the contributions of either information stream by manipulating the precision of sensory evidence and priors, where many alternative approaches vary just one \cite{goodwin2026predictive}.

During the predictive language task, participants complete 60, 120 or 200 listening trials in which a sentence stem (everything but a final ``target" word) is played for participants, followed by a brief interstimulus delay and then an acoustically degraded target word. For example, participants may hear the sentence stem ``The ship disappears into the thick" followed by a brief delay and then ``fog," the target word. Target words were degraded using noise vocoding with either 1, 3, 6 or 12 channels used; words were increasingly intelligible with more channels. Participants first rate the clarity of the word they heard on a scale of 0-100, report the word they think they heard verbally, and rate their confidence from 0-100 (zero being least clear/confident). 

The features of sentence stems and target words are varied systematically across the stimulus dataset to parse differential contributions of prior expectations (sentence stem context) and sensory evidence (target words) in forming a particular belief about the target word. In a separate norming study, Knolle et al. ~\cite{knolle2026guided} calculate Shannon entropy of the sentence stems and cloze probabilities for the target words (the proportion of participants who gave this word when presented with the sentence stem). Sentence/target pairs in the predictive language task thus fall into one of five categories:

\begin{itemize}
    \item \textit{low entropy-match}: a sentence stem's context strongly predicts a word which is the target word
    \item \textit{low entropy-mismatch}: a sentence stem's context strongly predicts a word \textit{other than} the target word
    \item \textit{medium entropy-high cloze}: a sentence stem's context somewhat predicts an unsurprising word which is the target word
    \item \textit{medium entropy-low cloze}: a sentence stem's context somewhat predicts a surprising word which is the target word
    \item \textit {high entropy}: a sentence stem weakly predicts many possible words.
\end{itemize}
Thus entropy reflects the contextual uncertainty presented by the sentence stem, while cloze probability measures the surprisal of the sentence-final target word. Target words vary by their acoustic degradation, presented at four vocoding levels ranging from almost unintelligible to highly intelligible, and their cloze probability. Forcing participants to report the word they believe they heard along with their confidence allows the task to identify trials in which participants experience task-based hallucinations: they hear what they are \textit{expecting} to hear, given the sentence context, rather than the actual target word. High entropy sentences, low cloze target words, ``mismatch" trials and degraded audio all increase the trial-based likelihood of a task-based hallucination, but individuals vary in their integration of sensory evidence and assignment of weight to priors. 

Sentences and target words are varied systematically across three datasets: Mini (60 trials), Midi (60 trials), and Maxi (80 trials). Within each, vocoding levels are latin-square such that every sentence and target word combination is heard at every level of acoustic degradation. We carry entropy and cloze probability values from Knolle et al. ~\cite{knolle2026guided} and adapt the implementation of their Mini and Midi datasets to suit our within-subjects chatbot design. We counterbalance the assignment of participants to a particular stimulus set to ensure that every possible version is experienced by a near-equal number of participants and that no participant experiences the same sentence stem twice. Our approach yields 16 indices to which participants are assigned by order of arrival, representing each stimulus set at least three times in our data. Spoken words are transcribed using Whisper-medium and processed for phonetic transcription errors using Soundex coding and Jaro-Winkler similarity with a threshold of 0.8.

\subsection{Hierarchical mixed effects model}
We adapt the computational modeling approach of Knolle et al. ~\cite{knolle2026guided} to examine the effects of affectively rich chatbot interactions on prior weighting. We assume that participants maximize their likelihood of being correct on any given trial. Consequently, in any given trial individuals will update their beliefs based on their prior expectations (formed from the sentence stem) and inbound sensory evidence (the variably degraded target word). More formally, a participant assigns a probability to the correctness of their answer based on the sentence stem which is updated to a posterior value using the new sensory evidence available from presentation of the target word. Since participants are either correct (1) or incorrect (0), the probability of being correct is Bernoulli distributed while the prior and posterior distributions are beta-distributed. Per Bayes' rule, the belief update can be computed as:
\begin{equation}
\text{posterior}_i = \text{cloze\_spoken}_i + \frac{1}{\nu_i + 1}\left(\text{correct}_i - \text{cloze\_spoken}_i\right)
\label{eq:update}
\end{equation}
where $\text{posterior}_i$ is the posterior probability of the participant's spoken answer for trial $i$, computed from participants' responses in the study data itself,
$\text{cloze\_spoken}_i$ is the (previously computed) cloze probability of the participant's answer given the sentence stem, and 
$\text{correct}_i$ indicates whether the spoken word matched the target.
The learning rate $1/(\nu_i + 1)$ determines how far the expectation is updated toward the outcome, where $\nu_i>0$ can be interpreted as the weight of the prior relative to the sensory evidence and reflects the implied number of previous Bernoulli observations \cite{mathys2020hierarchical, knolle2026guided}. 

We fit the Bayesian belief update model to our study data and model $\nu_i$ for every trial and participant. To test our hypothesis that the affective chatbot will increase reliance on priors, we implement a hierarchical mixed effects model adapted from Knolle et al. ~\cite{knolle2026guided} which includes task parameters cloze, entropy, acoustic degradation (number of vocoding channels; higher is easier) and clarity ratings as predictors at the trial-level and a participant-level random intercept reflecting person-to-person baseline prior-drivenness.

\begin{align}
\log(\nu_i) &= \beta_{1i} + \beta_{2i} \times \text{channels}_i + \beta_{3i} \times \text{entropy}_i \nonumber\\
&\quad + \beta_{4i} \times \text{cloze\_stem}_i + \beta_{5i} \times \text{clarity}_i + u_{0j[i]} \label{eq:lognu}\\[6pt]
\beta_{ki} &= \gamma_{1k} + \gamma_{2k} \times \text{condition}_i + \gamma_{3k} \times \text{spq}_{j[i]} \nonumber\\
&\quad + \gamma_{4k} \times \text{condition}_i \times \text{spq}_{j[i]} \label{eq:beta}\\[6pt]
\gamma_{lk} &\sim N(0, 0.2), \quad u_{0j} \sim N(0, \sigma_0), \quad \sigma_0 \sim N^{+}(0, 0.5) \label{eq:priors}
\end{align}
where $i$ indexes trial number, $j[i]$ is the participant completing trial $i$, $k$ indexes the five trial-level coefficients, and $l$ indexes the four terms from which each coefficient is composed. $\beta_{ki}$ are trial-level coefficients and $\gamma_{lk}$ are population-level coefficients.
$\text{condition}_i$ is 0 for neutral and 1 for affective chatbot rounds, and $\text{spq}_j$ is participant $j$'s SPQ total, z-scored across participants. $u_{0j}$ reflects participant $j$'s estimated deviation in baseline $\log(\nu)$ from the population value predicted for their SPQ score, applied to all of their trials; positive values indicate greater reliance on priors than predicted. $\sigma_0$ is the population standard deviation of these deviations.


As part of our exploratory analyses which underpin participant selection for a planned neuroimaging study, we construct a second model designed to characterize participant-specific baseline prior- or sensory-drivenness and chatbot effects. To elucidate how individuals vary in terms of prior-drivenness and chatbot effect, we leverage a second model:
\begin{align}
\log(\nu_i) &= \beta_{1i} + \beta_{2i} \times \text{channels}_i + \beta_{3i} \times \text{entropy}_i \nonumber\\
&\quad + \beta_{4i} \times \text{cloze\_stem}_i + \beta_{5i} \times \text{clarity}_i \nonumber\\
&\quad + u_{0j[i]} + u_{1j[i]} \times \text{condition}_i \label{eq:lognu_m4}\\[6pt]
\beta_{ki} &= \gamma_{1k} + \gamma_{2k} \times \text{condition}_i \label{eq:beta_m4}\\[6pt]
\begin{pmatrix} u_{0j} \\ u_{1j} \end{pmatrix} &\sim
N\!\left(\begin{pmatrix} 0 \\ 0 \end{pmatrix},
\begin{pmatrix} \sigma_0^2 & \rho\,\sigma_0\sigma_1 \\ \rho\,\sigma_0\sigma_1 & \sigma_1^2 \end{pmatrix}\right) \label{eq:mvn_m4}\\[6pt]
\gamma_{lk} &\sim N(0, 0.2), \quad \sigma_0, \sigma_1 \sim N^{+}(0, 0.5), \quad \boldsymbol{\Omega} \sim \text{LKJ}(2) \label{eq:priors_m4}
\end{align}
where $i$ indicates the trial, $j$ the participant; $i$, $k$ indexes the five trial-level coefficients, and $l$ indexes the two terms that make up each coefficient. We remove the term for SPQ from the $\gamma_{lk}$  population-level coefficients to ensure that between-person variation is absorbed by the participant-level random intercept regardless of SPQ contribution. Here, $u_{1j}$ is a given participant's deviation from the population chatbot effect, so that their own chatbot effect is $\gamma_{21} + u_{1j}$. $\sigma_0$ and $\sigma_1$ are the between-participant standard deviations of $u_{0j}$ and $u_{1j}$. $\rho$ is a term added following exploration of the data to directly estimate the correlation between $u_{0j}$ and $u_{1j}$ as a parameter of the model following indications that participants may be pushed \textit{further} in the direction they already leaned by the affective chatbot, and $\boldsymbol{\Omega}$ is their $2 \times 2$ correlation matrix. $N^{+}$ denotes a half-normal distribution. A positive $\rho$ means that participants who rely more on priors at baseline are also shifted further toward their priors by the affective chatbot. We give $\boldsymbol{\Omega}$ an LKJ(2) prior, which mildly regularizes $\rho$ toward zero for a conservative estimate. 

Finally, both models' posterior distributions of all parameters are estimated using the rstan software package \cite{standevelopmentteam2025rstan} to implement Hamiltonian Monte Carlo sampling across 4 chains with 2000 iterations each (including 1000 warmup draws).
\end{appendices}

\end{document}